\documentclass[
    aps,
    prl,
    10pt,
    twocolumn,
    nofootinbib
]{revtex4-2}

\usepackage{amsmath,amssymb}
\usepackage{bbm}
\usepackage{bm}

\usepackage{graphicx}
\usepackage{xcolor}

\usepackage{tikz}
\usepackage[compat=1.1.0]{tikz-feynman}
\usetikzlibrary{positioning,decorations.pathmorphing}

\usepackage{hyperref}

\newif\ifstandaloneheadings
\standaloneheadingsfalse

\begin{document}

\title{\texorpdfstring
{Corrections to the $B_{(s)}\to\pi(K)$ form factor $f_+(q^2)$
in light-cone sum rules at $\mathcal{O}(\alpha_s^2\beta_0)$}
{Corrections to the B(s) → π(K) form factor f+(q²)
in light-cone sum rules at O(αₛ²β₀)}}

\author{Aoife Bharucha}
\email{aoife.bharucha@cnrs.fr}
\author{Eduardo Velásquez Álvarez}
\email{eduardo.velasquez-alvarez@univ-amu.fr}
\affiliation{%
 Aix Marseille Univ, Université de Toulon, CNRS, CPT, Marseille, France}%

\date{\today}

\begin{abstract}
We calculate the twist-2 $\mathcal{O}(\alpha_s^2\beta_0)$ correction to the spectral density entering the light-cone sum rule for $f_B f_+(q^2)$ in $B\to\pi$ at finite, low $q^2$, using the asymptotic pion distribution amplitude. The result also applies to $B_s\to K$ using the asymptotic kaon distribution amplitude and neglecting the strange-quark and kaon masses in the hard-scattering kernel. This extends the previous result at $q^2=0$ and provides an ingredient for improved determinations of $|V_{ub}|$ from both decay channels.
\end{abstract}

\maketitle

The magnitude of the Cabibbo-Kobayashi-Maskawa matrix element $|V_{ub}|$ serves as an input in tests of the Standard Model (SM), either via precision predictions for processes which could be sensitive to physics beyond the SM, or by overconstraining the unitarity triangle. In particular, the constraint on the side of the triangle obtained from $|V_{ub}|$ (tree-driven) can be compared with the constraint from $\sin 2\beta$ (loop-driven). Inclusive and exclusive determinations of $|V_{ub}|$ remain in tension, with the recent HFLAV analysis reporting values of $(4.06\pm0.16)\,10^{-3}$ and $(3.43\pm0.12)\,10^{-3}$, respectively, a discrepancy of more than $3\sigma$~\cite{HFLAV:2024ctg}.

For exclusive determinations, the hadronic matrix element for $B\to\pi\ell\nu_\ell$ is parametrised in terms of two form factors,
\begin{equation}
\langle\pi(p)|\bar{u}\gamma_\mu b|B(p_B)\rangle
=p^+_\mu f_+(q^2)+p^-_\mu f_-(q^2),
\label{eq:FFdefinition}
\end{equation}
where $p^\pm=p_B\pm p$, $p_B$ and $p$ are the momenta of the $B$ and $\pi$ mesons, respectively, and $q=p_B-p$. For vanishing lepton masses, only $f_+$ contributes to the differential decay rate,
\begin{equation}
 \frac{d\Gamma}{dq^2}=\frac{G_F^2 |V_{ub}|^2}{192 \pi^3 m_B^3} \lambda^{3/2}(q^2) |f_+(q^2)|^2,
\end{equation}
with $\lambda(q^2)=(m_B^2+m_\pi^2-q^2)^2-4 m_B^2 m_\pi^2$, so that $|V_{ub}|$ is obtained from a measured rate once $f_+$ is known. The same expression holds for $B_s\to K\ell\nu_\ell$ upon replacing $B$ with $B_s$ and $\pi$ with $K$. 

While $B\to\pi$ remains the cleanest channel, with measurements from the previous $B$ factories~\cite{BaBar:2012thb,Belle:2013hlo} and ongoing measurements at Belle~II~\cite{Kou:2018nap,BelleII:2024Vub}, $B_s\to K$ is increasingly in the spotlight owing to the large data set available at LHCb, which has already measured $|V_{ub}|/|V_{cb}|$ from this decay~\cite{LHCb:2020ist}. The appropriate tools for the form factors for both channels are light-cone sum rules (LCSR) at low $q^2$ and lattice QCD (LQCD) at high $q^2$.
For $B\to\pi$, LQCD results with $N_f=2+1$ dynamical flavours come from HPQCD~\cite{Dalgic:2006dt}, FNAL/MILC~\cite{FermilabLattice:2015mwy} and RBC/UKQCD~\cite{Flynn:2015mha}, and, using M\"obius domain-wall fermions, from JLQCD~\cite{Colquhoun:2022atw}, where the last three enter the FLAG 2024 average~\cite{FLAG2024}. For $B_s\to K$, form factors have been computed by HPQCD~\cite{Bouchard:2014ypa}, RBC/UKQCD~\cite{Flynn:2015mha,Flynn:2023nhi}, FNAL/MILC~\cite{FermilabLattice:2019ikx}, and ALPHA in the HQET limit~\cite{Bahr:2016ayy}.

On the LCSR side, the leading-twist $\mathcal{O}(\alpha_s)$ correction to the $B\to\pi$ form factor was calculated in Refs.~\cite{Khodjamirian:1997ub,BBB98}, and the light-meson distribution amplitude (DA) calculations of $B\to\pi$, $B\to K$ and $B_s\to K$ were extended to include higher twist and updated inputs in Refs.~\cite{Ball:2001fp,Ball:2004ye,Duplancic:2008ix,Duplancic:2008tk}, with the $B\to\pi$ width and $|V_{ub}|$ studied in Ref.~\cite{Khodjamirian:2011ub}. In 2012, the leading-twist $\mathcal{O}(\alpha_s^2\beta_0)$ corrections to $f_+(0)$ were calculated, yielding $f_+(0)=0.261^{+0.020}_{-0.023}$~\cite{Bharucha:2012wy}. Despite a sizeable correction of approximately $9\%$ to $f_B$, the effect on $f_+(0)$ was only approximately $2\%$, supporting the expected cancellation between $f_+f_B$ and $f_B$ when both are computed from sum rules. Note that this cancellation reinforces the idea that $f_B$ should be calculated in sum rules to the same perturbative order as $f_B f_+$ in the numerator. Twist-5 and twist-6 corrections were found to be very small, supporting the convergence of the twist expansion~\cite{Rusov:2017chr,Khodjamirian:2017fxg}, where Ref.~\cite{Khodjamirian:2017fxg} also provides the main LCSR analysis of $B_s\to K$ since 2012. Unitarity bounds and extrapolation have been used in Bayesian analyses of $B\to\pi$~\cite{Imsong:2014oqa}, including fits to the most precise LQCD results~\cite{Leljak:2021vte}. An alternative approach uses $B$-meson DAs~\cite{Wang:2015vgv,Lu:2018cfc,Gubernari:2018wyi,Carvunis:2024koh}, and an $\mathcal{O}(\alpha_s^2\beta_0)$ calculation of $B\to\pi$ with this method has recently appeared~\cite{Huang:2025jsa}, which is complementary to the light-meson DA approach considered here.

In this letter, we extend the $\mathcal{O}(\alpha_s^2 \beta_0)$ corrections to $f_+$ at $q^2=0$ to finite, low $q^2$, where experimental precision is maximal and where additional points improve the sensitivity to $|V_{ub}|$. We present the fermionic two-loop corrections, proportional to $N_f$, to the leading-twist spectral density for $f_B f_+(q^2)$ entering the LCSR with the pion DA. Our results can also be used in the two-loop LCSR calculation of the $B_s\to K$ form factor, within the asymptotic DA approximation and neglecting the strange-quark and kaon masses in the hard-scattering kernel; corrections to these approximations are left for future work. Including higher-order corrections is expected to reduce the residual dependence on the $b$-quark mass scheme and on the renormalisation and factorisation scales, although the numerical size of this effect is not investigated here. A full numerical study and fits to $|V_{ub}|$ are left for future work.

To calculate the form factor $f_+(q^2)$ using LCSR, we consider the
correlator of two quark currents sandwiched between the vacuum and the pion,
\begin{align}
\Pi_\mu(p_B^2,q^2)={}&im_b\int d^Dx\,e^{-ip_B\cdot x}
\langle\pi(p)|T\{j_W^\dagger(0)j_B(x)\}|0\rangle\notag\\
={}&p^+_\mu\Pi_+(p_B^2,q^2)+p^-_\mu\Pi_-(p_B^2,q^2),
\label{eq:correlator2}
\end{align}
where the weak current is $j_W=\bar b\gamma_\mu u$ and the $B$ meson
interpolating current is $j_B=\bar b i\gamma_5 d$.
The residue of the $B$ meson pole in $\Pi_+$ is determined by the form
factor $f_+(q^2)$ and the decay constant $f_B$, defined by
\begin{equation}
m_b\langle0|\bar d i\gamma_5 b|B\rangle=m_B^2 f_B.
\end{equation}
Inserting a complete set of hadronic states, one obtains the dispersion
representation
\begin{equation}
\Pi_+(p_B^2,q^2)=
\frac{m_B^2 f_B f_+(q^2)}{m_B^2-p_B^2}
+\int_{s_{\rm had}}^\infty ds\,
\frac{\rho_{\rm had}(s,q^2)}{s-p_B^2},
\label{eq:PiHad}
\end{equation}
where $\rho_{\rm had}$ is the hadronic spectral density
associated with higher hadronic states and $s_{\rm had}$
denotes the physical threshold for their contribution in
the $B$ meson channel.

Alternatively, in the region where the virtualities $m_b^2-p_B^2$
and $m_b^2-q^2$ are sufficiently large compared to
$\Lambda_{\mathrm{QCD}}^2$, the correlator is dominated by
near-light-cone distances. Expanding about $x^2=0$ and restricting ourselves to two-particle contributions, the collinear factorisation of the correlator can be written schematically as
\begin{equation}
\Pi_+(p_B^2,q^2)
=\sum_n\int_0^1du\,
\mathcal T_+^{(n)}(u;\mu)\phi^{(n)}(u;\mu^2)\,,
\label{eq:conv}
\end{equation}
where the superscript $n$ denotes the twist,
$\mathcal T_+^{(n)}$ are the perturbatively calculable
hard-scattering kernels, and $\phi^{(n)}$ are the
corresponding non-perturbative light-cone distribution amplitudes
(DAs).
The operator definitions of the pion DAs and their twist
decomposition are given in Refs.~\cite{BBB98,Duplancic:2008ix}.
The leading-twist pion DA is denoted by $\phi(u,\mu^2)$ and is
normalised to unity. Here $u$ and $\bar u=1-u$ are the quark and
antiquark momentum fractions, respectively, and $\mu$ is the
factorisation scale.

In what follows we restrict ourselves to leading twist.
The corresponding contribution to Eq.~\eqref{eq:conv}
admits a dispersion representation in $p_B^2$,
\begin{equation}
\Pi_+^{\mathrm{T2}}(p_B^2,q^2)=
\int_{m_b^2}^\infty ds\,
\frac{\rho_{\mathrm{T2}}(s,q^2)}{s-p_B^2},
\label{eq:PiLC}
\end{equation}
where $\rho_{\mathrm{T2}}$ is the leading-twist QCD spectral density,
and subtraction terms, which vanish under the Borel transformation,
are omitted. The partonic threshold is $m_b^2$ in the massless
light-quark limit. In the quark-hadron duality approximation, the
contribution of higher hadronic states is modelled by the QCD
spectral density integrated above an effective continuum threshold
$s_0$, which need not coincide with $s_{\rm had}$. When retaining
only the leading-twist contribution, this amounts
to the replacement
\begin{equation}
\int_{s_{\rm had}}^\infty ds\,\frac{\rho_{\rm had}(s,q^2)}{s-p_B^2}
\simeq\int_{s_0}^\infty ds\,\frac{\rho_{\mathrm{T2}}(s,q^2)}{s-p_B^2}.
\end{equation}
Equating the dispersion representations in
Eqs.~\eqref{eq:PiHad} and \eqref{eq:PiLC},
subtracting the continuum contribution using the
quark-hadron duality approximation and performing
a Borel transformation in $p_B^2$,
we isolate the $B$ meson pole and obtain the leading-twist
contribution to the form factor,
\begin{equation}
f_+^{\mathrm{T2}}(q^2)=\frac{1}{f_Bm_B^2}
\int_{m_b^2}^{s_0}ds\,\rho_{\mathrm{T2}}(s,q^2)
e^{-(s-m_B^2)/M^2},
\label{eq:finalSR}
\end{equation}
where $M^2$ is the Borel parameter. The Borel transformation suppresses the contribution of higher
hadronic states. The parameters $s_0$ and $M^2$ are chosen by
requiring convergence of the light-cone expansion, suppression
of the continuum contribution and stability of the sum-rule
prediction with respect to variations of these parameters. The higher-twist
contributions required for the full form factor are not considered here.

We calculate the two-loop corrections to the hard-scattering kernel
proportional to $N_f$, the number of quark flavours, treating the quarks
in the fermion loop as massless. As in the Brodsky--Lepage--Mackenzie
(BLM) approach~\cite{Brodsky:1982gc,Brodsky:1997dh}, these corrections
are related to the fermionic part of the one-loop QCD $\beta$-function,
$\beta_0=11C_A/3-2N_f/3$, where $C_A=3$. The large-$\beta_0$
contribution is obtained by na\"{i}ve non-Abelianisation
(NNA)~\cite{Broadhurst:1994se,Beneke:1994qe,BBB95}.
We perform the calculation in the chiral limit, $p^2=0$, using
na\"{i}ve dimensional regularisation with $D=4-2\epsilon$ and an
anticommuting $\gamma_5$, which can be safely applied here since all traces contain an even number of $\gamma_5$ matrices.

We denote by $\mathcal T_\mu^{\mathrm{T2}}$ the leading-twist
hard-scattering kernel of $\Pi_\mu$, whose coefficient of $p^+_\mu$
is the leading-twist kernel in Eq.~\eqref{eq:conv}. We expand
$\mathcal T_\mu^{\mathrm{T2}}$ in powers of $\alpha_s$,
\begin{align}
\mathcal T_\mu^{\mathrm{T2}}=
\mathcal T_\mu^{(0)}+a_s\mathcal T_\mu^{(1)}
+a_s^2N_f\mathcal T_\mu^{(2,N_f)}+\cdots,
\label{eq:PiT2}
\end{align}
where $a_s=\alpha_s/(4\pi)$ and the superscripts now denote
perturbative orders rather than twist. We use analogous notation
for the perturbative expansions of other quantities throughout this
work. The ellipsis denotes the remaining two-loop contributions
and higher perturbative orders.

The one-loop correction to the leading-twist kernel, calculated
in Ref.~\cite{BBB98}, can be written as
\begin{equation}
\mathcal T_\mu^{(1)}=
\frac{\mathcal N}{4}\int_k\frac{g^{\alpha\beta}}{k^2+i0}
F^{\mathrm T}_{\mu,\alpha\beta},
\label{eq:T1bare}
\end{equation}
where $\mathcal N=-i(4\pi)^2 C_F f_\pi m_b$, with $C_F=4/3$
the colour factor and $f_\pi$ the pion decay constant.
We use the loop measure
\begin{equation}
\int_k\equiv\left(\frac{e^{\gamma_E}\mu^2}{4\pi}\right)^\epsilon
\int\frac{d^Dk}{(2\pi)^D},
\label{eq:loopmeasure}
\end{equation}
where $\gamma_E$ is the Euler--Mascheroni constant and $\mu$ is the
scale introduced in dimensional regularisation.
The tensor $F^{\mathrm T}_{\mu,\alpha\beta}$ contains the traces
and fermionic propagators associated with the one-loop topologies,
\begin{align}
F^{\mathrm T}_{\mu,\alpha\beta}=
F^{\mathrm{WV}}_{\mu,\alpha\beta}+F^{\mathrm{BV}}_{\mu,\alpha\beta}
+F^{\mathrm{BX}}_{\mu,\alpha\beta}+F^{\mathrm{SE}}_{\mu,\alpha\beta}
+F^{\mathrm{LSE}}_{\mu,\alpha\beta},
\label{eq:FT}
\end{align}
where WV, BV, BX and SE denote the weak vertex, $B$ vertex, box
and bottom-quark self-energy diagrams, respectively, and LSE denotes
the two external light-quark self-energy diagrams. The latter are
scaleless in the massless on-shell limit and vanish in dimensional
regularisation. Expressions for the corresponding traces can be found
in Ref.~\cite{Bharucha:2012wy}.

\begin{figure*}[t]
    \centering
    \scalebox{0.95}{%
    \begin{minipage}{0.24\textwidth}
        \centering
        \begin{tikzpicture}
            \begin{feynman}
                \vertex (q1);
                \vertex [right=2cm of q1] (B1);
                \vertex [right=0.5cm of q1] (y);
                \vertex [below left=0.79cm and 0.79cm of B1] (z);
                \vertex [below right=0.25cm and 0.25cm of z] (c1);
                \vertex [above left=0.25cm and 0.25cm of z] (c2);
                \vertex [above left=0.75cm and 0.75cm of q1] (q2);
                \vertex [above right=0.75cm and 0.75cm of B1] (B2);
                \vertex [below=2cm of q1] (up) {$up$};
                \vertex [below=1.5cm of B1] (x);
                \vertex [below=2cm of B1] (ubarp) {$\bar u p$};
                \diagram*{
                    (q2) -- [boson, edge label={$q$}] (q1),
                    (q1) -- (y) -- (B1),
                    (B2) -- [scalar, edge label'={$p_B$}] (B1),
                    (q1) -- (up),
                    (B1) -- (x) -- (ubarp),
                    (x) -- [gluon] (c1),
                    (c1) -- [half left, looseness=1.6] (c2)
                         -- [half left, looseness=1.6] (c1),
                    (c2) -- [gluon] (y)
                };
            \end{feynman}
        \end{tikzpicture}
        \par\vspace{0.15cm}
        $B$-vertex
    \end{minipage}%
    \hspace{0.5cm}%
    \begin{minipage}{0.24\textwidth}
        \centering
        \begin{tikzpicture}
            \begin{feynman}
                \vertex (q1);
                \vertex [right=1.5cm of q1] (y);
                \vertex [below right=0.79cm and 0.79cm of q1] (z);
                \vertex [below left=0.25cm and 0.25cm of z] (c1);
                \vertex [above right=0.25cm and 0.25cm of z] (c2);
                \vertex [right=2cm of q1] (B1);
                \vertex [above left=0.75cm and 0.75cm of q1] (q2);
                \vertex [above right=0.75cm and 0.75cm of B1] (B2);
                \vertex [below=2cm of q1] (up) {$up$};
                \vertex [below=1.5cm of q1] (x);
                \vertex [below=2cm of B1] (ubarp) {$\bar u p$};
                \diagram*{
                    (q2) -- [boson, edge label={$q$}] (q1),
                    (q1) -- (y) -- (B1),
                    (B2) -- [scalar, edge label'={$p_B$}] (B1),
                    (q1) -- (x) -- (up),
                    (B1) -- (ubarp),
                    (x) -- [gluon] (c1),
                    (c1) -- [half left, looseness=1.6] (c2)
                         -- [half left, looseness=1.6] (c1),
                    (c2) -- [gluon] (y)
                };
            \end{feynman}
        \end{tikzpicture}
        \par\vspace{0.15cm}
        Weak vertex
    \end{minipage}%
    \hspace{0.5cm}%
    \begin{minipage}{0.24\textwidth}
        \centering
        \begin{tikzpicture}
            \begin{feynman}
                \vertex (q1);
                \vertex [right=2cm of q1] (B1);
                \vertex [above left=0.75cm and 0.75cm of q1] (q2);
                \vertex [above right=0.75cm and 0.75cm of B1] (B2);
                \vertex [below=2cm of q1] (up) {$up$};
                \vertex [below=1cm of q1] (x);
                \vertex [right=0.66cm of x] (c1);
                \vertex [below=2cm of B1] (ubarp) {$\bar u p$};
                \vertex [below=1cm of B1] (y);
                \vertex [left=0.66cm of y] (c2);
                \diagram*{
                    (q2) -- [boson, edge label={$q$}] (q1),
                    (q1) -- (B1),
                    (B2) -- [scalar, edge label'={$p_B$}] (B1),
                    (q1) -- (x) -- (up),
                    (B1) -- (y) -- (ubarp),
                    (x) -- [gluon] (c1),
                    (c1) -- [half left, looseness=1.8] (c2)
                         -- [half left, looseness=1.8] (c1),
                    (c2) -- [gluon] (y)
                };
            \end{feynman}
        \end{tikzpicture}
        \par\vspace{0.15cm}
        Box
    \end{minipage}%
    \hspace{0.5cm}%
    \begin{minipage}{0.24\textwidth}
        \centering
        \begin{tikzpicture}
            \begin{feynman}
                \vertex (q1);
                \vertex [right=2cm of q1] (B1);
                \vertex [right=0.5cm of q1] (x);
                \vertex [left=0.5cm of B1] (y);
                \vertex [below left=1cm and 1cm of B1] (z);
                \vertex [left=0.33cm of z] (c1);
                \vertex [right=0.33cm of z] (c2);
                \vertex [above left=0.75cm and 0.75cm of q1] (q2);
                \vertex [above right=0.75cm and 0.75cm of B1] (B2);
                \vertex [below=2cm of q1] (up) {$up$};
                \vertex [below=2cm of B1] (ubarp) {$\bar u p$};
                \diagram*{
                    (q2) -- [boson, edge label={$q$}] (q1),
                    (q1) -- (x) -- (y) -- (B1),
                    (B2) -- [scalar, edge label'={$p_B$}] (B1),
                    (q1) -- (up),
                    (B1) -- (ubarp),
                    (x) -- [gluon, out=-90, in=120, looseness=1.15] (c1),
                    (c1) -- [half left, looseness=1.6] (c2)
                         -- [half left, looseness=1.6] (c1)
                };
                \draw[decorate,
                    decoration={coil, aspect=0.75,
                        mirror=false, segment length=1.5mm}]
                    (y) to[out=-90, in=60, looseness=1.15] (c2);
            \end{feynman}
        \end{tikzpicture}
        \par\vspace{0.15cm}
        Self-energy
    \end{minipage}%
    }
    \caption{Feynman diagrams for the $\mathcal{O}(\alpha_s^2 N_f)$
    corrections to $\Pi_\mu^{\mathrm{T2}}$. From left to right, the
    $B$ vertex correction, weak vertex correction, box and bottom-quark
    self-energy diagrams are shown. The external quarks are on shell
    with momenta as indicated. The dashed line represents the
    pseudoscalar interpolating current carrying momentum $p_B$.}
    \label{fig:diags}
\end{figure*}
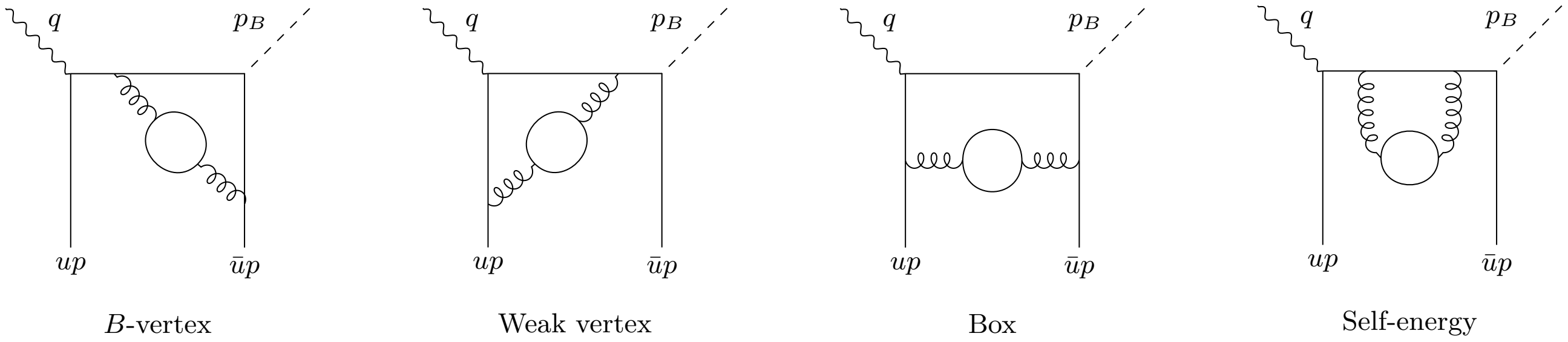

Inserting a massless fermion loop into the gluon propagator in
Eq.~\eqref{eq:T1bare}, and performing the fermion-loop integration,
we obtain the two-loop coefficient
\begin{widetext}
\begin{equation}
\mathcal T_\mu^{(2,N_f)}=-\mathcal N
\int_k\frac{e^{\gamma_E\epsilon}\Gamma(\epsilon)\Gamma(2-\epsilon)^2}
{\Gamma(4-2\epsilon)}
\left(\frac{-k^2-i0}{\mu^2}\right)^{-\epsilon}
\frac{1}{k^2+i0}
\left(g^{\alpha\beta}-\frac{k^\alpha k^\beta}{k^2+i0}\right)
F^{\mathrm T}_{\mu,\alpha\beta}.
\label{eq:T2bare}
\end{equation}
\end{widetext}
With the one-loop normalisation in Eq.~\eqref{eq:T1bare}, the
fermion-loop insertion gives the overall minus sign in
Eq.~\eqref{eq:T2bare}.
The cancellation of the terms proportional to $k^\alpha k^\beta$ in the sum of diagrams provides an additional check~\cite{Melic:2001wb}.
The four contributing
two-loop topologies are shown in Fig.~\ref{fig:diags}.

The remaining loop integration is performed separately for each
of the four diagrams. We first reduce the tensor integrals to
scalar integrals using \texttt{FeynCalc}~\cite{Mertig:1990an}
and express them in terms of Feynman parameters. As for the correlator in Eq.~\eqref{eq:correlator2}, we retain only the coefficient of $p^+_\mu$ in the two-loop kernel, denoted by $\mathcal T_+^{(2,N_f)}$. We use the analogous notation $\mathcal T_+^{(0)}$
and $\mathcal T_+^{(1)}$ for the tree-level and one-loop kernels,
respectively. The remaining Feynman-parameter integrations are performed
at fixed $u$.
Unlike Ref.~\cite{Bharucha:2012wy}, here we retain the dependence on $q^2$
throughout the calculation. The Feynman-parameter integrals are evaluated
analytically using \texttt{Mathematica}, with a library of indefinite
integrals constructed to handle recurring integrands. Each integral is
checked numerically, and the results for the individual diagrams are
independently checked using \texttt{PySecDec}~\cite{Borowka:2017idc}.
Using identities for logarithms and polylogarithms, we simplify the sum
of the four diagrams to obtain $\mathcal T_+^{(2,N_f)}$, containing
single and double poles in $\epsilon$.

The next step is to renormalise the two-loop kernel, i.e.~remove the poles
arising due to UV and collinear IR divergences. The UV divergences are removed by renormalisation of
the QCD coupling, the bottom-quark mass and, where required, the
quark currents, while the collinear IR divergences are absorbed
into the DA. The weak
vector current $j_W$ is finite due to the
vector Ward identity. The axial Ward identity for the
flavour-changing current, together with the anticommuting-$\gamma_5$
prescription, implies that the
product $m_b j_B$ is finite in the
massless light-quark limit.

We employ the $\overline{\mathrm{MS}}$ scheme.
For simplicity, we identify the renormalisation and
factorisation scales, $\mu_R=\mu_F=\mu$, which can
in principle be chosen independently.
We relate the bare and renormalised quantities through
\begin{align}
\alpha_{s,0}&=Z_{\alpha_s}\alpha_s(\mu),\qquad
m_{b,0}=Z_m m_b(\mu),\notag\\
\phi_0(u)&=\int_0^1dv\,Z_\phi(u,v)\phi(v,\mu^2).
\label{eq:Zdefinitions}
\end{align}
Here $\alpha_{s,0}$ denotes the dimensionless bare coupling in
the loop-measure convention of Eq.~\eqref{eq:loopmeasure}.
The convolution structure of the DA renormalisation follows
from the non-local nature of the light-cone operator defining
the DA, whose renormalisation mixes different parton momentum
fractions. The corresponding UV counterterm cancels the
collinear singularities of the hard-scattering
kernel~\cite{Melic:2001wb}.
The coefficient of $a_s^2N_f$ in the renormalised scalar kernel in the
$\overline{\mathrm{MS}}$ scheme is given by
\begin{align}
\mathcal T_{+,\rm ren}^{(2,N_f)}(u)={}&
\mathcal T_+^{(2,N_f)}(u)
+Z_{\alpha_s}^{(1,N_f)}\mathcal T_+^{(1)}(u)\notag\\
&+Z_m^{(2,N_f)}m_b
\frac{\partial\mathcal T_+^{(0)}(u)}{\partial m_b}\notag\\
&+\int_0^1dv\,\mathcal T_+^{(0)}(v)Z_\phi^{(2,N_f)}(v,u).
\label{eq:renormalisation}
\end{align}
The relevant coefficients of the coupling and mass renormalisation
constants are given by~\cite{Pascual:1984zb}
\begin{align}
Z_{\alpha_s}^{(1,N_f)}=\frac{2}{3\epsilon},\quad
Z_m^{(2,N_f)}=C_F\left(-\frac{1}{\epsilon^2}+\frac{5}{6\epsilon}\right).
\end{align}
Although the $\overline{\mathrm{MS}}$ renormalisation constants contain
only poles in $\epsilon$, the coupling counterterm generates a finite
contribution through the product of its $1/\epsilon$ pole and the
$\mathcal{O}(\epsilon)$ term of the one-loop kernel. The latter must
therefore be retained. No such contributions arise from the mass and DA
counterterms involving the tree-level kernel.

The DA renormalisation kernel can be reconstructed from the
Efremov--Radyushkin--Brodsky--Lepage (ERBL) evolution kernel~\cite{MikhailovRadyushkin1985,Melic:2001wb}.
At the order considered it reads
\begin{equation}
Z_\phi^{(2,N_f)}(u,v)=\frac{2[V_0(u,v)]_+}{3\epsilon^2}
+\frac{C_F[V_N(u,v)]_+}{\epsilon}\,\,,
\label{eq:DAcounterterm}
\end{equation}
where 
$2[V_0(u,v)]_+$ and $2C_F[V_N(u,v)]_+$ 
correspond to the
coefficients of $a_s$ and $a_s^2N_f$, respectively, in the
ERBL evolution kernel $V$, see Ref.~\cite{Melic:2001wb} for the definition.
The $+$ prescription is defined by
$[V(u,v)]_+=V(u,v)-\delta(u-v)\int_0^1dt\,V(t,v)$, ensuring
that the DA remains normalised to unity. The double-pole term
is generated by the running of the coupling
in the one-loop DA renormalisation, whereas the single-pole term
comes from the fermionic two-loop evolution kernel.
Including all three counterterms in
Eq.~\eqref{eq:renormalisation}, the $1/\epsilon^2$
and $1/\epsilon$ poles cancel, leaving a finite
hard-scattering kernel in the limit $\epsilon\to0$.

Before convolving the renormalised kernel with the DA,
we must account for the scale dependence of the latter.
We take the leading-twist pion DA to be asymptotic at
a reference scale $\mu_0$,
i.e.~$\phi(u,\mu_0^2)=\phi_{\infty}(u)=6u(1-u)$,
and evolve it to the factorisation scale $\mu$.
While the asymptotic DA is invariant under one-loop ERBL
evolution, a correction at two loops is required in the
$\overline{\mathrm{MS}}$ scheme. The corresponding fermionic coefficient is given by~\cite{MikhailovRadyushkin1985,Melic:2001wb}
\begin{align}
\Delta&\phi^{(2,N_f)}(u;\mu^2)\notag\\
&=2C_F\log\left(\frac{\mu^2}{\mu_0^2}\right)
\int_0^1\!dv\,[V_N(u,v)]_+\,\phi_{\infty}(v).
\label{eq:DAevolution}
\end{align}
For brevity, the dependence on the reference scale $\mu_0$ and the kinematic arguments of the hard-scattering kernels are left implicit.
At the order considered, this correction only arises with
the tree-level kernel. We therefore obtain
\begin{align}
\Pi_+^{(2,N_f)}(p_B^2,q^2;\mu)=&\int_0^1du\,\Big[\mathcal T_{+,\rm ren}^{(2,N_f)}(u;\mu)\,\phi_{\infty}(u)
\notag\\
&+\mathcal T_+^{(0)}(u;\mu)\,
\Delta\phi^{(2,N_f)}(u;\mu^2)\Big].
\label{eq:uconvolution}
\end{align}
The use of the asymptotic DA considerably simplifies
the convolution.
Corrections from non-zero Gegenbauer moments at the reference
scale are left for future work.
Using the same integration strategy as for the Feynman-parameter
integrals, we perform the convolution analytically in the region
$0<q^2<p_B^2<m_b^2$. The resulting multiple polylogarithms are
simplified using functional identities valid in this kinematic region.

We analytically continue the correlator in $p_B^2$ at fixed $q^2$,
taking $p_B^2=s\pm i0$ on the two sides of the partonic cut and choosing
the branches of the logarithms and polylogarithms consistently with the
Feynman prescription.
The corresponding spectral density coefficient is obtained from the
discontinuity across the cut,
\begin{equation}
\rho_{\mathrm{T2}}^{(2,N_f)}(s,q^2;\mu)=\frac{1}{2\pi i}\operatorname{Disc}_{p_B^2=s}
\Pi_+^{(2,N_f)}(p_B^2,q^2;\mu).
\label{eq:discontinuity}
\end{equation}
The resulting spectral density is expressed in terms of real logarithms,
dilogarithms and trilogarithms for $0<q^2<m_b^2<s$.
For $\mu_0=\mu$, we check the result at several finite-$q^2$
points against the discontinuity obtained by numerical integration
of the renormalised kernel along a deformed contour in the complex
$u$ plane. In the $\overline{\mathrm{MS}}$ scheme it also
agrees in the limit $q^2\to0$ with our independently calculated
zero-momentum-transfer result. The resulting spectral density is
manifestly real and has no singularities within the region
$0<q^2<m_b^2<s$.

Having obtained the fermionic two-loop spectral density, we apply
the NNA prescription by replacing $N_f\to-3\beta_0/2$ in the
fermionic contribution, including the DA evolution correction.
The leading-twist spectral density then takes the form
\begin{equation}
\rho_{\mathrm{T2}}=\rho_{\mathrm{T2}}^{(0)}
+a_s\rho_{\mathrm{T2}}^{(1)}+a_s^2\beta_0\rho_{\mathrm{T2}}^{(2,\beta_0)}+\cdots,
\label{eq:rhoexpansion}
\end{equation}
where the ellipsis includes the remaining two-loop contributions
and higher perturbative orders.

The corresponding spectral density coefficient in the pole-mass scheme is
obtained from
\begin{equation}
\rho_{\mathrm{T2},\mathrm{pole}}^{(2,\beta_0)}=
\rho_{\mathrm{T2}}^{(2,\beta_0)}
-d_{2,\beta_0}m_b\frac{\partial\rho_{\mathrm{T2}}^{(0)}}{\partial m_b}.
\label{eq:massconversion}
\end{equation}
The additional term follows from expressing the $\overline{\mathrm{MS}}$
mass in terms of the
pole mass using $m_b^{\mathrm{pole}}=m_b(1+a_s d_1+a_s^2\beta_0\,d_{2,\beta_0}
+\cdots)$.
Here $d_{2,\beta_0}$, the coefficient
of $a_s^2\beta_0$, is given by~\cite{Gray:1990yh}
\begin{equation}
d_{2,\beta_0}=\frac32 C_F\biggl(
\frac{71}{12}+\frac{2\pi^2}{3}
+\frac{13}{3}\,L_\mu+L_\mu^2\biggr),
\label{eq:masscoefficient}
\end{equation}
where $L_\mu=\log(\hat{\mu}^2)$ and $\hat{\mu}^2=\mu^2/m_b^2$.
At this order all masses on the right-hand side of
Eq.~\eqref{eq:massconversion} are identified with the pole mass.
The complete analytical result in the pole-mass scheme, including
the DA evolution correction, is given in
Appendix~\ref{app:spectraldensity}.
In the limit $q^2\to0$, we compare our result in the pole-mass
scheme with that of Ref.~\cite{Bharucha:2012wy}.
Our results agree, up to typographical errors in the published expression and a term related to the Larin prescription for $\gamma_5$~\cite{Larin:1993tq}, which was included there in error and is absent for an anticommuting $\gamma_5$.
As a further check of our result in the pole-mass scheme,
we verify that the explicit $\mu$ dependence of the two-loop
correction cancels the scale dependence introduced by the
running of $\alpha_s$ in the one-loop
contribution~\cite{Duplancic:2008ix}. This cancellation
requires including the evolution of the DA.

In summary, we have calculated the fermionic two-loop corrections to the leading-twist spectral density entering the LCSR for $f_Bf_+(q^2)$, extending the previously available result at $q^2=0$ to finite momentum transfer. We calculated the hard-scattering kernel for each two-loop topology by tensor reduction and analytical integration over the Feynman parameters. The sum of the diagrams was renormalised in the $\overline{\mathrm{MS}}$ scheme, including the DA counterterm required for the cancellation of the collinear divergences. We performed the convolution of the kernel with the asymptotic pion DA, evolved from the reference scale $\mu_0$ to the factorisation scale $\mu$, and obtained the spectral density from the analytic continuation of the correlator and its discontinuity in $p_B^2$. The $\mathcal O(\alpha_s^2\beta_0)$ contribution was obtained by na\"{i}ve non-Abelianisation, and the result was converted to the pole-mass scheme. The analytical integrations were checked numerically and each diagram was cross-checked independently with \texttt{PySecDec}. The spectral density was checked against the discontinuity obtained by numerical convolution of the renormalised kernel and against the independently calculated $q^2=0$ result.

The result applies to the LCSR for the $B\to\pi$ form factor at low and intermediate $q^2$, where experimental precision is maximal and LCSR complements lattice QCD, and, neglecting the strange-quark and kaon masses in the $\mathcal{O}(\alpha_s^2\beta_0)$ contributions to the hard-scattering kernel and using the asymptotic kaon DA, to the $B_s\to K$ form factor. A numerical study will allow us to assess the size of the two-loop corrections, the resulting effect on the residual scale and mass-scheme dependence, and the impact on the extraction of $|V_{ub}|$ from semileptonic decay data. Further extensions include non-asymptotic Gegenbauer moments of the leading-twist DAs, the strange-quark and kaon mass corrections for $B_s\to K$, and two-loop contributions beyond the large-$\beta_0$ approximation. With data on $B\to\pi\ell\nu$ and $B_s\to K\ell\nu$ expected from Belle~II and LHCb, these results will contribute to fits for precise values of $|V_{ub}|$.\\[.6cm]

\begin{acknowledgments}
We are grateful to Mattias Sj\"o for useful discussions concerning the loop calculations and for help with \texttt{PySecDec}, and to Alexander Khodjamirian for his support throughout this work. Eduardo Velásquez Álvarez acknowledges financial support from Aix-Marseille Université through a Presidential Doctoral Contract (Contrat doctoral, contingent « Président »).
\end{acknowledgments}

\par
\twocolumngrid
\appendix
\setcounter{secnumdepth}{1}
\section{Analytical expression for the two-loop spectral density}
\label{app:spectraldensity}

We give the analytical expression for $\rho_{\mathrm{T2},\mathrm{pole}}^{(2,\beta_0)}$.
It includes the evolution
of the asymptotic pion DA from $\mu_0$ to $\mu$ and the NNA factor
$-3/2$, in accordance with the perturbative expansion in
Eq.~\eqref{eq:rhoexpansion}. We use the dimensionless variables
\begin{equation}
\hat{q}^2=\frac{q^2}{m_b^2},\quad \hat{s}=\frac{s}{m_b^2},
\quad \hat{\mu}_0^2=\frac{\mu_0^2}{m_b^2},
\end{equation}
where $m_b$ is the pole mass, $\mu$ is the common renormalisation
and factorisation scale and $\mu_0$ is the reference scale of the
asymptotic DA. In addition to $L_\mu$ defined above, we use
$L_{\mu_0}=\log(\hat{\mu}_0^2)$.
The result is given in the kinematic region
$0<\hat{q}^2<1<\hat{s}$, in which all logarithmic arguments are positive and all
polylogarithmic arguments are real and smaller than unity.
The $q^2=0$ result follows by taking the limit $\hat{q}^2\to0$.
The light-cone expansion requires $q^2$ to remain sufficiently
below the heavy-quark threshold.

Within the approximations discussed above, the corresponding
spectral density for the $B_s\to K$ transition is obtained
by replacing $f_\pi$ with $f_K$.

The analytical result in Eq.~\eqref{eq:rhoNNLO}
is also provided in \texttt{Mathematica} format
as an ancillary file.

\par
\onecolumngrid
\begingroup
\raggedbottom
\allowdisplaybreaks[4]

\begin{align}
\rho_{\mathrm{T2},\mathrm{pole}}^{(2,\beta_0)}=&
-\frac{C_Ff_\pi}{4\hat{s}(\hat{s}-\hat{q}^2)^3}
\Biggl\{\frac{1-\hat{q}^2}{\hat{q}^2}
\bigl[\hat{q}^2(19\hat{q}^2\hat{s}-71\hat{s}^2+116\hat{s}-64)
-12\hat{s}(\hat{s}-1)\bigr]\log(1-\hat{q}^2)
-4\bigl[6\hat{q}^4(\hat{s}-1)\notag\\
&-\hat{q}^2(49\hat{s}^2+12\hat{s}-6)
+\hat{s}^2(73-9\hat{s})\bigr]\log(\hat{s})
+(\hat{s}-1)\bigl[\hat{q}^2(24\hat{q}^2-433\hat{s}+104)
-91\hat{s}^2\notag\\
&+524\hat{s}-128\bigr]\log(\hat{s}-1)
+(\hat{s}-\hat{q}^2)\log(\hat{s}-\hat{q}^2)
\Biggl[19\hat{s}^2+24\hat{s}-24-\hat{q}^2(43\hat{s}-24)\notag\\
&+3\hat{s}\biggl(2(1-\hat{q}^2)
\log\left(\frac{1-\hat{q}^2}{\hat{s}-1}\right)
+(\hat{s}-\hat{q}^2)
\left(4L_\mu+\log\left(\frac{\hat{s}^4}
{(\hat{s}-1)^6(\hat{s}-\hat{q}^2)}\right)\right)
\biggr)\Biggr]\notag\\
&+(1-\hat{q}^2)\log(1-\hat{q}^2)
\bigl[\hat{s}(13\hat{s}-3\hat{q}^2-10)\log(1-\hat{q}^2)
+8(\hat{s}-1)(5\hat{s}+3)\log(\hat{s})\notag\\
&-12(\hat{s}-1)(3\hat{s}+4)\log(\hat{s}-1)\bigr]
-6\bigl[\hat{q}^2\hat{s}(\hat{q}^2-17\hat{s}+21)
+4\hat{q}^2+2\hat{s}^3+19\hat{s}^2-26\hat{s}-4\bigr]
\log^2(\hat{s})\notag\\
&-8\hat{s}\bigl[\hat{q}^2(17\hat{s}-26)-26\hat{s}+35\bigr]
\log(\hat{s})\log(\hat{s}-1)
+3\bigl[4\hat{q}^4\hat{s}
+\hat{q}^2(23\hat{s}^2-55\hat{s}+24)+7\hat{s}^3\notag\\
&-37\hat{s}^2+58\hat{s}-24\bigr]\log^2(\hat{s}-1)
+2(1-\hat{q}^2)(\hat{s}-1)\hat{s}
\Biggl[\log^3\left(\frac{1-\hat{q}^2}{\hat{s}-1}\right)
-2\log^3\left(\frac{\hat{s}}{\hat{s}-1}\right)\notag\\
&-4\log^3(\hat{s}-1)
+6\left(\log(\hat{s}-1)-L_\mu\right)
\log\left(\frac{\hat{s}}{\hat{s}-1}\right)
\log\left(\frac{\hat{s}^3(\hat{s}-1)}{(1-\hat{q}^2)^2}\right)
+2\pi^2\left(L_\mu+\log\left(
\frac{1-\hat{q}^2}{\hat{s}^3(\hat{s}-1)}\right)\right)\Biggr]\notag\\
&+12L_\mu
\Bigl[(\hat{s}-1)
\bigl(-2\hat{q}^4+\hat{q}^2(6\hat{s}+2)
+3\hat{s}(\hat{s}-3)\bigr)
+(1-\hat{q}^2)
\bigl((\hat{q}^2\hat{s}-3\hat{s}^2+4\hat{s}-2)
\log(1-\hat{q}^2)\notag\\
&-2\hat{s}^2\log(\hat{s})\bigr)
-(\hat{s}-1)
\bigl(\hat{q}^2(9\hat{s}-4)+\hat{s}^2-10\hat{s}+4\bigr)
\log(\hat{s}-1)\Bigr]
-4(1-\hat{q}^2)\hat{s}\biggl[19\hat{s}\notag\\
&-3\hat{q}^2-16
+6(\hat{s}-1)\left(L_\mu-\log(\hat{s})\right)\biggr]
\operatorname{Li}_2\left(\frac{\hat{q}^2}{\hat{q}^2-1}\right)
-12(1-\hat{q}^2)\hat{s}(\hat{s}-\hat{q}^2)
\operatorname{Li}_2\left(\frac{\hat{q}^2}{\hat{s}}\right)\notag\\
&-12(1-\hat{q}^2)
\biggl[2(\hat{q}^2\hat{s}-2\hat{s}+1)
+(\hat{s}-1)\hat{s}
\log\left(\frac{1-\hat{q}^2}{\hat{s}-1}\right)\biggr]
\operatorname{Li}_2\left(\frac{1-\hat{q}^2}{1-\hat{s}}\right)\notag\\
&+12\biggl[\hat{q}^2(15\hat{s}^2-21\hat{s}-4)
-\hat{s}^3-19\hat{s}^2+26\hat{s}+4
+2(1-\hat{q}^2)(\hat{s}-1)\hat{s}
\left(\log\left(\hat{s}(\hat{s}-1)^4\right)-3L_\mu\right)\biggr]
\operatorname{Li}_2\left(\frac{1}{\hat{s}}\right)\notag\\
&+12(1-\hat{q}^2)(\hat{s}-1)\hat{s}
\biggl[-4\operatorname{Li}_3\left(\frac{\hat{q}^2}{\hat{q}^2-1}\right)
-4\operatorname{Li}_3(1-\hat{s})
+8\operatorname{Li}_3\left(\frac{1}{\hat{s}}\right)\notag\\
&-2\operatorname{Li}_3\left(\frac{\hat{q}^2}{\hat{s}}\right)
+2\operatorname{Li}_3\left(
\frac{1-\hat{s}^{-1}}{1-\hat{q}^{-2}}\right)
+7\operatorname{Li}_3\left(\frac{1-\hat{q}^2}{1-\hat{s}}\right)
+9\zeta(3)\biggr]
+(\hat{s}-1)\bigl[-100\hat{q}^4\notag\\
&+\hat{q}^2(178\hat{s}+88)
+\hat{s}(132\hat{s}-262)\bigr]
-\frac{2\pi^2}{3}
\bigl[\hat{q}^2(74\hat{s}^2-110\hat{s}+18)
-6\hat{q}^4\hat{s}+3\hat{s}^3\notag\\
&-98\hat{s}^2+137\hat{s}-18\bigr]
-4\hat{s}(L_\mu-L_{\mu_0})
\Biggl[(1-\hat{q}^2)(\hat{s}-1)
\biggl(\pi^2-15
-3\log^2\left(\frac{1-\hat{q}^2}{\hat{s}-1}\right)\biggr)\notag\\
&-3(\hat{s}-\hat{q}^2)(1-\hat{q}^2)
\log\left(\frac{1-\hat{q}^2}{\hat{s}-\hat{q}^2}\right)
-3(\hat{s}-\hat{q}^2)(\hat{s}-1)
\log\left(\frac{\hat{s}-1}{\hat{s}-\hat{q}^2}\right)
\Biggr]\Biggr\}.
\label{eq:rhoNNLO}
\end{align}

\endgroup

\par
\twocolumngrid
\bibliographystyle{apsrev4-2}
\bibliography{Refs}

@article{HFLAV:2024ctg,
    author = {Banerjee, S. and others},
    collaboration = {Heavy Flavor Averaging Group (HFLAV)},
    title = {{Averages of $b$-hadron, $c$-hadron, and $\tau$-lepton properties as of 2023}},
    journal = {Phys. Rev. D},
    volume = {113},
    number = {1},
    pages = {012008},
    year = {2026},
    doi = {10.1103/x87q-tld5},
    eprint = {2411.18639},
    archivePrefix = {arXiv},
    primaryClass = {hep-ex}
}

@article{BaBar:2012thb,
    author = {Lees, J. P. and others},
    collaboration = {BaBar},
    title = {{Branching fraction and form-factor shape measurements of exclusive charmless semileptonic $B$ decays and determination of $|V_{ub}|$}},
    journal = {Phys. Rev. D},
    volume = {86},
    pages = {092004},
    year = {2012},
    doi = {10.1103/PhysRevD.86.092004},
    eprint = {1208.1253},
    archivePrefix = {arXiv},
    primaryClass = {hep-ex}
}

@article{Belle:2013hlo,
    author = {Sibidanov, A. and others},
    collaboration = {Belle},
    title = {{Study of exclusive $B\to X_u\ell\nu$ decays and extraction of $|V_{ub}|$ using full reconstruction tagging at the Belle experiment}},
    journal = {Phys. Rev. D},
    volume = {88},
    number = {3},
    pages = {032005},
    year = {2013},
    doi = {10.1103/PhysRevD.88.032005},
    eprint = {1306.2781},
    archivePrefix = {arXiv},
    primaryClass = {hep-ex}
}

@article{Kou:2018nap,
    author = {Altmannshofer, W. and others},
    editor = {Kou, E. and Urquijo, P.},
    collaboration = {Belle-II},
    title = {{The Belle II Physics Book}},
    journal = {PTEP},
    volume = {2019},
    number = {12},
    pages = {123C01},
    year = {2019},
    doi = {10.1093/ptep/ptz106},
    eprint = {1808.10567},
    archivePrefix = {arXiv},
    primaryClass = {hep-ex},
    note = {[Erratum: PTEP 2020, 029201 (2020)]}
}

@article{BelleII:2024Vub,
    author = {Adachi, I. and others},
    collaboration = {Belle II},
    title = {{Determination of $|V_{ub}|$ from simultaneous measurements of untagged $B^0\to\pi^-\ell^+\nu_\ell$ and $B^+\to\rho^0\ell^+\nu_\ell$ decays}},
    journal = {Phys. Rev. D},
    volume = {111},
    number = {11},
    pages = {112009},
    year = {2025},
    doi = {10.1103/jnwn-ts6q},
    eprint = {2407.17403},
    archivePrefix = {arXiv},
    primaryClass = {hep-ex}
}

@article{LHCb:2020ist,
    author = {Aaij, R. and others},
    collaboration = {LHCb},
    title = {{First observation of the decay $B_s^0 \to K^-\mu^+\nu_\mu$ and Measurement of $|V_{ub}|/|V_{cb}|$}},
    journal = {Phys. Rev. Lett.},
    volume = {126},
    number = {8},
    pages = {081804},
    year = {2021},
    doi = {10.1103/PhysRevLett.126.081804},
    eprint = {2012.05143},
    archivePrefix = {arXiv},
    primaryClass = {hep-ex}
}

@article{Dalgic:2006dt,
    author = {Gulez, Emel and Gray, Alan and Wingate, Matthew and Davies, Christine T. H. and Lepage, G. Peter and Shigemitsu, Junko},
    collaboration = {HPQCD},
    title = {{$B$ Meson Semileptonic Form Factors from Unquenched Lattice QCD}},
    journal = {Phys. Rev. D},
    volume = {73},
    pages = {074502},
    year = {2006},
    doi = {10.1103/PhysRevD.73.074502},
    eprint = {hep-lat/0601021},
    archivePrefix = {arXiv},
    note = {Erratum: Phys. Rev. D 75 (2007) 119906}
}

@article{FermilabLattice:2015mwy,
    author = {Bailey, Jon A. and others},
    collaboration = {Fermilab Lattice, MILC},
    title = {{$|V_{ub}|$ from $B\to\pi\ell\nu$ decays and (2+1)-flavor lattice QCD}},
    journal = {Phys. Rev. D},
    volume = {92},
    number = {1},
    pages = {014024},
    year = {2015},
    doi = {10.1103/PhysRevD.92.014024},
    eprint = {1503.07839},
    archivePrefix = {arXiv},
    primaryClass = {hep-lat}
}

@article{Flynn:2015mha,
    author = {Flynn, J. M. and Izubuchi, T. and Kawanai, T. and Lehner, C. and Soni, A. and Van de Water, R. S. and Witzel, O.},
    title = {{$B \to \pi \ell \nu$ and $B_s \to K \ell \nu$ form factors and $|V_{ub}|$ from 2+1-flavor lattice QCD with domain-wall light quarks and relativistic heavy quarks}},
    journal = {Phys. Rev. D},
    volume = {91},
    number = {7},
    pages = {074510},
    year = {2015},
    doi = {10.1103/PhysRevD.91.074510},
    eprint = {1501.05373},
    archivePrefix = {arXiv},
    primaryClass = {hep-lat}
}

@article{Colquhoun:2022atw,
    author = {Colquhoun, Brian and Hashimoto, Shoji and Kaneko, Takashi and Koponen, Jonna},
    collaboration = {JLQCD},
    title = {{Form factors of $B\to\pi\ell\nu$ and a determination of $|V_{ub}|$ with M\"obius domain-wall fermions}},
    journal = {Phys. Rev. D},
    volume = {106},
    number = {5},
    pages = {054502},
    year = {2022},
    doi = {10.1103/PhysRevD.106.054502},
    eprint = {2203.04938},
    archivePrefix = {arXiv},
    primaryClass = {hep-lat}
}

@article{FLAG2024,
    author = {Aoki, Y. and others},
    collaboration = {Flavour Lattice Averaging Group (FLAG)},
    title = {{FLAG Review 2024}},
    journal = {Phys. Rev. D},
    publisher = {American Physical Society},
    volume = {113},
    number = {1},
    pages = {014508},
    year = {2026},
    doi = {10.1103/nfzp-p5dn},
    eprint = {2411.04268},
    archivePrefix = {arXiv},
    primaryClass = {hep-lat}
}

@article{Bouchard:2014ypa,
    author = {Bouchard, C. M. and Lepage, G. Peter and Monahan, Christopher and Na, Heechang and Shigemitsu, Junko},
    title = {{$B_s \to K \ell \nu$ form factors from lattice QCD}},
    journal = {Phys. Rev. D},
    volume = {90},
    pages = {054506},
    year = {2014},
    doi = {10.1103/PhysRevD.90.054506},
    eprint = {1406.2279},
    archivePrefix = {arXiv},
    primaryClass = {hep-lat}
}

@article{Flynn:2023nhi,
    author = {Flynn, J. M. and Hill, R. C. and J{\"u}ttner, A. and Soni, A. and Tsang, J. T. and Witzel, O.},
    collaboration = {RBC/UKQCD},
    title = {{Exclusive semileptonic $B_s\to K\ell\nu$ decays on the lattice}},
    journal = {Phys. Rev. D},
    volume = {107},
    number = {11},
    pages = {114512},
    year = {2023},
    doi = {10.1103/PhysRevD.107.114512},
    eprint = {2303.11280},
    archivePrefix = {arXiv},
    primaryClass = {hep-lat}
}

@article{FermilabLattice:2019ikx,
    author = {Bazavov, Alexei and others},
    collaboration = {Fermilab Lattice, MILC},
    title = {{$B_s\to K\ell\nu$ decay from lattice QCD}},
    journal = {Phys. Rev. D},
    volume = {100},
    number = {3},
    pages = {034501},
    year = {2019},
    doi = {10.1103/PhysRevD.100.034501},
    eprint = {1901.02561},
    archivePrefix = {arXiv},
    primaryClass = {hep-lat}
}

@article{Bahr:2016ayy,
    author = {Bahr, Felix and Banerjee, Debasish and Bernardoni, Fabio and Joseph, Anosh and Koren, Mateusz and Simma, Hubert and Sommer, Rainer},
    collaboration = {ALPHA},
    title = {{Continuum limit of the leading-order HQET form factor in $B_s \to K\ell\nu$ decays}},
    journal = {Phys. Lett. B},
    volume = {757},
    pages = {473--479},
    year = {2016},
    doi = {10.1016/j.physletb.2016.03.088},
    eprint = {1601.04277},
    archivePrefix = {arXiv},
    primaryClass = {hep-lat}
}

@article{Khodjamirian:1997ub,
    author = {Khodjamirian, A. and Ruckl, R. and Weinzierl, S. and Yakovlev, Oleg I.},
    title = {{Perturbative QCD correction to the $B\to\pi$ transition form factor}},
    journal = {Phys. Lett. B},
    volume = {410},
    pages = {275--284},
    year = {1997},
    doi = {10.1016/S0370-2693(97)00936-2},
    eprint = {hep-ph/9706303},
    archivePrefix = {arXiv}
}

@article{BBB98,
    author = {Bagan, E. and Ball, Patricia and Braun, Vladimir M.},
    title = {{Radiative corrections to the decay $B\to\pi e\nu$ and the heavy quark limit}},
    journal = {Phys. Lett. B},
    volume = {417},
    pages = {154--162},
    year = {1998},
    doi = {10.1016/S0370-2693(97)01371-3},
    eprint = {hep-ph/9709243},
    archivePrefix = {arXiv}
}

@article{Ball:2001fp,
    author = {Ball, Patricia and Zwicky, Roman},
    title = {{Improved analysis of $B\to\pi e\nu$ from QCD sum rules on the light-cone}},
    journal = {JHEP},
    volume = {10},
    number = {10},
    pages = {019},
    year = {2001},
    doi = {10.1088/1126-6708/2001/10/019},
    eprint = {hep-ph/0110115},
    archivePrefix = {arXiv}
}

@article{Ball:2004ye,
    author = {Ball, Patricia and Zwicky, Roman},
    title = {{New results on $B \to \pi, K, \eta$ decay formfactors from light-cone sum rules}},
    journal = {Phys. Rev. D},
    volume = {71},
    pages = {014015},
    year = {2005},
    doi = {10.1103/PhysRevD.71.014015},
    eprint = {hep-ph/0406232},
    archivePrefix = {arXiv}
}

@article{Duplancic:2008ix,
    author = {Duplan{\v{c}}i{\'c}, G. and Khodjamirian, A. and Mannel, Th. and Meli{\'c}, B. and Offen, N.},
    title = {{Light-cone sum rules for $B \to \pi$ form factors revisited}},
    journal = {JHEP},
    volume = {04},
    number = {04},
    pages = {014},
    year = {2008},
    doi = {10.1088/1126-6708/2008/04/014},
    eprint = {0801.1796},
    archivePrefix = {arXiv},
    primaryClass = {hep-ph}
}

@article{Duplancic:2008tk,
    author = {Duplan{\v{c}}i{\'c}, G. and Meli{\'c}, B.},
    title = {{$B, B_s \to K$ form factors: an update of light-cone sum rule results}},
    journal = {Phys. Rev. D},
    volume = {78},
    pages = {054015},
    year = {2008},
    doi = {10.1103/PhysRevD.78.054015},
    eprint = {0805.4170},
    archivePrefix = {arXiv},
    primaryClass = {hep-ph}
}

@article{Khodjamirian:2011ub,
    author = {Khodjamirian, Alexander and Mannel, Thomas and Offen, Nikolaus and Wang, Yu-Ming},
    title = {{$B \to \pi \ell \nu$ Width and $|V_{ub}|$ from QCD Light-Cone Sum Rules}},
    journal = {Phys. Rev. D},
    volume = {83},
    pages = {094031},
    year = {2011},
    doi = {10.1103/PhysRevD.83.094031},
    eprint = {1103.2655},
    archivePrefix = {arXiv},
    primaryClass = {hep-ph}
}

@article{Bharucha:2012wy,
    author = {Bharucha, Aoife},
    title = {{Two-loop Corrections to the $B\to\pi$ Form Factor from QCD Sum Rules on the Light-Cone and $|V_{ub}|$}},
    journal = {JHEP},
    volume = {05},
    number = {05},
    pages = {092},
    year = {2012},
    doi = {10.1007/JHEP05(2012)092},
    eprint = {1203.1359},
    archivePrefix = {arXiv},
    primaryClass = {hep-ph}
}

@article{Rusov:2017chr,
    author = {Rusov, A. V.},
    title = {{Higher-twist effects in light-cone sum rule for the $B \to \pi$ form factor}},
    journal = {Eur. Phys. J. C},
    volume = {77},
    pages = {442},
    year = {2017},
    doi = {10.1140/epjc/s10052-017-5000-9},
    eprint = {1705.01929},
    archivePrefix = {arXiv},
    primaryClass = {hep-ph}
}

@article{Khodjamirian:2017fxg,
    author = {Khodjamirian, Alexander and Rusov, Aleksey V.},
    title = {{$B_{s}\to K \ell \nu_\ell$ and $B_{(s)} \to \pi (K) \ell^+\ell^-$ decays at large recoil and CKM matrix elements}},
    journal = {JHEP},
    volume = {08},
    number = {08},
    pages = {112},
    year = {2017},
    doi = {10.1007/JHEP08(2017)112},
    eprint = {1703.04765},
    archivePrefix = {arXiv},
    primaryClass = {hep-ph}
}

@article{Imsong:2014oqa,
    author = {Sentitemsu Imsong, I. and Khodjamirian, Alexander and Mannel, Thomas and van Dyk, Danny},
    title = {{Extrapolation and unitarity bounds for the $B\to\pi$ form factor}},
    journal = {JHEP},
    volume = {02},
    number = {02},
    pages = {126},
    year = {2015},
    doi = {10.1007/JHEP02(2015)126},
    eprint = {1409.7816},
    archivePrefix = {arXiv},
    primaryClass = {hep-ph}
}

@article{Leljak:2021vte,
    author = {Leljak, Domagoj and Meli{\'c}, Bla{\v{z}}enka and van Dyk, Danny},
    title = {{The $\overline{B}\to\pi$ form factors from QCD and their impact on $|V_{ub}|$}},
    journal = {JHEP},
    volume = {07},
    number = {07},
    pages = {036},
    year = {2021},
    doi = {10.1007/JHEP07(2021)036},
    eprint = {2102.07233},
    archivePrefix = {arXiv},
    primaryClass = {hep-ph}
}

@article{Wang:2015vgv,
    author = {Wang, Y.-M. and Shen, Y.-L.},
    title = {{QCD corrections to $B \to \pi$ form factors from light-cone sum rules}},
    journal = {Nucl. Phys. B},
    volume = {898},
    pages = {563--604},
    year = {2015},
    doi = {10.1016/j.nuclphysb.2015.07.016},
    eprint = {1506.00667},
    archivePrefix = {arXiv},
    primaryClass = {hep-ph}
}

@article{Lu:2018cfc,
    author = {L{\"u}, Cai-Dian and Shen, Yue-Long and Wang, Yu-Ming and Wei, Yan-Bing},
    title = {{QCD calculations of $B \to \pi, K$ form factors with higher-twist corrections}},
    journal = {JHEP},
    volume = {01},
    number = {01},
    pages = {024},
    year = {2019},
    doi = {10.1007/JHEP01(2019)024},
    eprint = {1810.00819},
    archivePrefix = {arXiv},
    primaryClass = {hep-ph}
}

@article{Gubernari:2018wyi,
    author = {Gubernari, N. and Kokulu, A. and van Dyk, D.},
    title = {{$B \to P$ and $B \to V$ form factors from $B$-meson light-cone sum rules beyond leading twist}},
    journal = {JHEP},
    volume = {01},
    number = {01},
    pages = {150},
    year = {2019},
    doi = {10.1007/JHEP01(2019)150},
    eprint = {1811.00983},
    archivePrefix = {arXiv},
    primaryClass = {hep-ph}
}

@article{Carvunis:2024koh,
    author = {Carvunis, A. and Mahmoudi, F. and Monceaux, Y.},
    title = {{Potential of light-cone sum rules without semiglobal quark-hadron duality}},
    journal = {Phys. Rev. D},
    volume = {110},
    number = {11},
    pages = {114008},
    year = {2024},
    doi = {10.1103/PhysRevD.110.114008},
    eprint = {2404.01290},
    archivePrefix = {arXiv},
    primaryClass = {hep-ph}
}

@article{Huang:2025jsa,
    author = {Huang, Yong-Kang and Li, Dong-Hao and L{\"u}, Cai-Dian and Shi, Bo-Xuan and Yu, Hui-Xin},
    title = {{Partial next-to-next-to-leading-order corrections to the $B\to\pi$ form factors from light-cone sum rules}},
    journal = {JHEP},
    volume = {10},
    number = {10},
    pages = {199},
    year = {2026},
    doi = {10.1007/JHEP10(2026)199},
    eprint = {2512.18866},
    archivePrefix = {arXiv},
    primaryClass = {hep-ph}
}

@article{Brodsky:1982gc,
    author = {Brodsky, Stanley J. and Lepage, G. Peter and Mackenzie, Paul B.},
    title = {{On the Elimination of Scale Ambiguities in Perturbative Quantum Chromodynamics}},
    journal = {Phys. Rev. D},
    volume = {28},
    pages = {228},
    year = {1983},
    doi = {10.1103/PhysRevD.28.228}
}

@article{Brodsky:1997dh,
    author = {Brodsky, Stanley J. and Ji, Chueng-Ryong and Pang, Alex and Robertson, David G.},
    title = {{Optimal renormalization scale and scheme for exclusive processes}},
    journal = {Phys. Rev. D},
    volume = {57},
    pages = {245--252},
    year = {1998},
    doi = {10.1103/PhysRevD.57.245},
    eprint = {hep-ph/9705221},
    archivePrefix = {arXiv}
}

@article{Broadhurst:1994se,
    author = {Broadhurst, David J. and Grozin, A. G.},
    title = {{Matching QCD and heavy-quark effective theory heavy-light currents at two loops and beyond}},
    journal = {Phys. Rev. D},
    volume = {52},
    pages = {4082--4098},
    year = {1995},
    doi = {10.1103/PhysRevD.52.4082},
    eprint = {hep-ph/9410240},
    archivePrefix = {arXiv}
}

@article{Beneke:1994qe,
    author = {Beneke, M. and Braun, Vladimir M.},
    title = {{Naive nonAbelianization and resummation of fermion bubble chains}},
    journal = {Phys. Lett. B},
    volume = {348},
    pages = {513--520},
    year = {1995},
    doi = {10.1016/0370-2693(95)00184-M},
    eprint = {hep-ph/9411229},
    archivePrefix = {arXiv}
}

@article{BBB95,
    author = {Bagan, E. and Ball, Patricia and Braun, Vladimir M. and Gosdzinsky, P.},
    title = {{Theoretical update of the semileptonic branching ratio of B mesons}},
    journal = {Phys. Lett. B},
    volume = {342},
    pages = {362--368},
    year = {1995},
    doi = {10.1016/0370-2693(94)01410-E},
    eprint = {hep-ph/9409440},
    archivePrefix = {arXiv},
    note = {[Erratum: Phys. Lett. B 374, 363--364 (1996)]}
}

@article{Melic:2001wb,
    author = {Melic, Blazenka and Nizic, Bene and Passek, Kornelija},
    title = {{BLM scale setting for the pion transition form-factor}},
    journal = {Phys. Rev. D},
    volume = {65},
    pages = {053020},
    year = {2002},
    doi = {10.1103/PhysRevD.65.053020},
    eprint = {hep-ph/0107295},
    archivePrefix = {arXiv}
}

@article{Mertig:1990an,
    author = {Mertig, R. and Bohm, M. and Denner, Ansgar},
    title = {{FEYN CALC: Computer algebraic calculation of Feynman amplitudes}},
    journal = {Comput. Phys. Commun.},
    volume = {64},
    pages = {345--359},
    year = {1991},
    doi = {10.1016/0010-4655(91)90130-D}
}

@article{Borowka:2017idc,
    author = {Borowka, S. and Heinrich, G. and Jahn, S. and Jones, S. P. and Kerner, M. and Schlenk, J. and Zirke, T.},
    title = {{pySecDec: A toolbox for the numerical evaluation of multi-scale integrals}},
    journal = {Comput. Phys. Commun.},
    volume = {222},
    pages = {313--326},
    year = {2018},
    doi = {10.1016/j.cpc.2017.09.015},
    eprint = {1703.09692},
    archivePrefix = {arXiv},
    primaryClass = {hep-ph}
}

@book{Pascual:1984zb,
    author = {Pascual, P. and Tarrach, R.},
    title = {{QCD: Renormalization for the Practitioner}},
    series = {Lecture Notes in Physics},
    publisher = {Springer},
    volume = {194},
    year = {1984},
    doi = {10.1007/3-540-12908-1}
}

@article{MikhailovRadyushkin1985,
    author = {Mikhailov, S. V. and Radyushkin, A. V.},
    title = {{Evolution Kernels in QCD: Two Loop Calculation in Feynman Gauge}},
    journal = {Nucl. Phys. B},
    volume = {254},
    pages = {89--126},
    year = {1985},
    doi = {10.1016/0550-3213(85)90213-5}
}

@article{Gray:1990yh,
    author = {Gray, N. and Broadhurst, D. J. and Grafe, W. and Schilcher, K.},
    title = {{Three-loop relation of quark $\overline{\mathrm{MS}}$ and pole masses}},
    journal = {Z. Phys. C},
    volume = {48},
    pages = {673--680},
    year = {1990},
    doi = {10.1007/BF01614703}
}

@article{Larin:1993tq,
    author = {Larin, S. A.},
    title = {{The Renormalization of the Axial Anomaly in Dimensional Regularization}},
    journal = {Phys. Lett. B},
    volume = {303},
    pages = {113--118},
    year = {1993},
    doi = {10.1016/0370-2693(93)90053-K},
    eprint = {hep-ph/9302240},
    archivePrefix = {arXiv}
}

\end{document}